\documentclass[11pt,a4paper]{article}
\usepackage{amssymb}
\usepackage[table]{xcolor}
\usepackage{amsfonts,amsmath,array,longtable}
\usepackage{comment}
\usepackage{enumerate}

\usepackage{hyperref}

\numberwithin{equation}{section}

\newcommand{\tr}{{\rm tr}}

\newcommand{\mL}{{\mathcal L}}

\newcommand{\mF}{{\mathcal F}}
\newcommand{\mR}{{\mathcal R}}

\newcommand{\mO}{{\mathcal O}}

\newcommand{\la}{\lambda}
\newcommand{\vf}{\varphi}

\newcommand{\vth}{\vartheta}
\newcommand{\de}{\delta}

\newcommand{\MatM}{ {\rm Mat}(n,\mathbb C) }

\newcommand{\mC}{\mathbb C}
\newcommand{\mZ}{\mathbb Z}

\newcommand{\mS}{\mathcal S}

\newcommand{\mD}{\mathcal D}

\renewcommand{\b}{\mathbf}

\newcommand{\Om}{\Omega}

\newtheorem{theorem}{Theorem}[section]
\newtheorem{proposition}{Proposition}[section]

\newenvironment{proof}{\par\noindent{\bf Proof.}}{\hfill$\scriptstyle\blacksquare$}

\def\beq{\begin{equation}}
\def\eq{\end{equation}}
\def\p{\partial}

\newcommand{\mats}[4]{\left(\begin{array}{cc}{#1}&{#2}\\ {#3}&{#4}
\end{array}\right)}

\def\res{\mathop{\hbox{Res}}\limits}

\begin{document}

\begin{center}

{\Large\bf Classical $r$-matrix structure and a Hitchin description}
\vspace{3mm}

{\Large\bf {of the elliptic spin Calogero–Inozemtsev system}}

\ \vspace{12mm}

{\Large D. Domanevsky}$\,^{\bullet\,\diamond}$
\quad\quad
{\Large A. Zotov}$\,^{\bullet\,\diamond}$

\vspace{8mm}

$\bullet$ --
{\itshape Institute for Theoretical and Mathematical Physics,\\
Lomonosov Moscow State University, Moscow, 119991, Russia}

$\diamond$ --
{\itshape Steklov Mathematical Institute of Russian Academy of Sciences,\\
8 Gubkina St., Moscow 119333, Russia}

{\small\rmfamily e-mails: danildom09@gmail.com, zotov@mi-ras.ru}

\end{center}

\hfill {\em Dedicated to our friend A.K. Pogrebkov }

\hfill {\em on the occasion of his 80th birthday.}

\begin{abstract}
We derive the classical dynamical $r$-matrix structure of the elliptic spin Calogero–Inozemtsev model.
The rank-one reduction yields the classical elliptic $r$-matrix for Takasaki’s spinless $2n\times 2n$ Lax matrix
with five arbitrary constants.
We also obtain the Lax matrix of the spin model by a $\mathbb Z_2$ reduction of Nekrasov’s four-point elliptic Gaudin system.
 This gives a Hitchin description of the model.
\end{abstract}

\bigskip



\section{Introduction}\label{sec1}
\setcounter{equation}{0}

The elliptic Calogero--Moser model associated with the root system
$A_{n-1}$ \cite{Ca,Ca71,Moser,OP76LMP,OP,OP81,SuthI,SuthII} has Hamiltonian
\beq\label{ra101}
 \begin{array}{c}
 \displaystyle{
 H^{\hbox{\tiny{CM}}}=\sum_{i=1}^n\frac{p_i^2}{2}
 -g^2\sum_{i>j}^n\wp(q_i-q_j)\,,
 }
 \end{array}
\eq
where $g$ is a coupling constant and $\wp$ is the Weierstrass elliptic
function on the elliptic curve with modulus $\tau$ (${\rm Im}(\tau)>0$).
 The particle momenta $p_i$ and positions $q_i$ are canonically conjugate, with Poisson brackets
\beq\label{ra1011}
 \begin{array}{c}
 \displaystyle{
\{p_i,q_j\}=\de_{ij}\,\qquad \{p_i,p_j\}=\{q_i,q_j\}=0\,.
 }
 \end{array}
\eq
The corresponding ${\rm BC}_n$ type system was originally proposed in \cite{OP76LMP,OP,OP81} with dependent coupling constants,
and then extended to five independent constants in
\cite{Inoz89}. It is called the Calogero--Inozemtsev model. This model is described by the Hamiltonian
\beq\label{ra102}
 \displaystyle{
 H^{\hbox{\tiny{CI}}}=\frac12\sum_{i=1}^n p_i^2
 -g^2\sum_{i<j}^n\Big(\wp(q_i-q_j)+\wp(q_i+q_j)\Big)
 -\frac12\sum_{i=1}^n\sum_{a=0}^3\bar\nu_a^2\wp(q_i+\Om_a)\,,
 }
\eq
where $\Om_a$ are the half-periods $0,1/2,(1+\tau)/2,\tau/2$ and
$g,\bar\nu_0,\bar\nu_1,\bar\nu_2,\bar\nu_3$ are independent coupling constants.

The spin generalization of (\ref{ra101}) \cite{BAB1994b,BAB,GH,KBBT,Woj} replaces $g^2$ by
$S_{ij}S_{ji}$, where $S\in{\rm Mat}(n,\mC)$ lies on a coadjoint orbit
of ${\rm GL}_n$. Its Hamiltonian is
\beq\label{ra103}
 \begin{array}{c}
 \displaystyle{
 H^{\hbox{\tiny{spin}}}=\sum_{i=1}^n\frac{p_i^2}{2}
 -\sum_{i>j}^n S_{ij}S_{ji}\wp(q_i-q_j)
 }
 \end{array}
\eq
and the Poisson brackets are
\beq\label{ra1031}
 \begin{array}{c}
 \displaystyle{
 \{S_{ij},S_{kl}\}=\de_{il}S_{kj}-\de_{kj}S_{il}\,.
 }
 \end{array}
\eq
The spin model is integrable on
the constraints $S_{11}=\cdots=S_{nn}={\rm const}$ generated by the action of the diagonal subgroup
of ${\rm GL}_n$.
On a rank-one orbit with $S_{ii}=g$, one has $S_{ij}S_{ji}=g^2$,
which gives (\ref{ra101}).

A spin generalization of (\ref{ra102}) was recently proposed in
\cite{ZDLax}. It contains two spin matrices
$A,B\in{\rm Mat}(n,\mC)$ and four parameters $\la_0,\ldots,\la_3$.
The Hamiltonian takes the form
\beq\label{ra104}
 \begin{array}{c}
 \displaystyle{
 H^{\hbox{\tiny{2-spin}}}=\frac12\sum_{i=1}^n p_i^2
 -\frac12\sum_{i\ne j}^n A_{ij}A_{ji}\wp(q_i-q_j)
 -\frac12\sum_{i,j=1}^n B_{ij}B_{ji}\wp(q_i+q_j)
 }
 \\
 \displaystyle{
 -\frac12\sum_{i=1}^n\sum_{a=0}^3
 \la_a(\la_a+B_{ii})\wp(q_i+\Om_a)\,.
 }
 \end{array}
\eq
%
The spin variables Poisson commute with $p_i,q_i$ and satisfy
\beq\label{ra105}
 \begin{array}{c}
 \displaystyle{
 \{A_{ij},A_{kl}\}=\de_{il}A_{kj}-\de_{kj}A_{il}\,,\qquad
 \{A_{ij},B_{kl}\}=\de_{il}B_{kj}-\de_{kj}B_{il}\,,
 }
 \\ \ \\
 \displaystyle{
 \{B_{ij},A_{kl}\}=\de_{il}B_{kj}-\de_{kj}B_{il}\,,\qquad
 \{B_{ij},B_{kl}\}=\de_{il}A_{kj}-\de_{kj}A_{il}\,.
 }
 \end{array}
\eq
The matrices $T^\pm=(A\pm B)/2$ thus describe two coadjoint orbits of
${\rm GL}_n$ with Poisson brackets
\beq\label{ra106}
 \begin{array}{c}
 \displaystyle{
 \{T^\pm_{ij},T^\pm_{kl}\}
 =\de_{il}T^\pm_{kj}-\de_{kj}T^\pm_{il}\,,\qquad
 \{T^+_{ij},T^-_{kl}\}=0\,.
 }
 \end{array}
\eq
For the diagonal reduction we fix $A_{11}=\cdots=A_{nn}={\rm const}$.

Setting $T^-=0$ gives the one-spin model $A=B$. Its rank-one reduction
at $A_{ii}=g$ recovers (\ref{ra102}) up to an additive constant, with
$\bar\nu_a=\la_a+g/2$.

An origin of the spin model (\ref{ra104}) is the ${\rm BC}_n$ type model of interacting tops
introduced recently in \cite{ZDLax}. Its quantum version is closely related to a
family of long-range spin chains \cite{MMZ,MMZ2}.
In the hyperbolic case, similar spin Calogero models with
 spectral-parameter-dependent Lax pairs were constructed in \cite{FeherPusztaiSym} by reducing geodesic motion
 on symmetric spaces and on
 simple Lie groups \cite{Feher1}.
In recent years, various spin generalizations of integrable elliptic many-body systems have attracted increasing interest
\cite{Arut1,Arut2,MuZ1,MuZ2}.

\paragraph{Purpose of the paper.} In this paper we derive the classical $r$-matrix structure for the
$2n\times 2n$ Lax matrix of the spin model (\ref{ra104}) and prove that its spectral
invariants are in involution on the reduced phase space.
Second, we perform reduction to the spinless Calogero-Inozemtsev model. In this way we obtain
the classical elliptic $r$-matrix structure for Takasaki's $2n\times 2n$ Lax representation.
To the best of our knowledge, this elliptic $r$-matrix is new.
An analogous result for the hyperbolic model with three independent coupling constants was obtained in \cite{PusztaiR}.
Finally, we obtain
the Lax matrix of the spin model by $\mZ_2$ reduction of the four-point Nekrasov's type \cite{NekGaudin} elliptic Gaudin model.
In our previous paper \cite{ZDLax} the coupling constants $\la_a$ from (\ref{ra104}) were introduced
as additional parameters. The description through $\mZ_2$ reduction provides the Hitchin type description.
Now the constants $\la_a$  acquire meaning of parameters of orbits at marked points on elliptic curve.
This allows to prove an algebraic integrability of the spin model. We leave this problem to our future work.

The paper is organized as follows.
Section~\ref{sec2} recalls the spin Calogero--Moser model of type $A_{n-1}$,
its rank-one reduction and Nekrasov's multispin extension.
Section~\ref{sec3} describes the Hamiltonians, Poisson brackets and Lax pairs
of the two-spin and one-spin Calogero--Inozemtsev models.
In Section~\ref{sec4} we derive the classical $r$-matrix exchange relation
and show that the spectral invariants Poisson commute after diagonal reduction.
Section~\ref{sec5} gives the rank-one reduction to Takasaki's spinless Lax pair
and derives its classical $r$-matrix.
In Section~\ref{sec6} we specify families of commuting spectral Hamiltonians
and identify the two-spin model with the diagonal reduction of a fixed
component of Nekrasov's four-point elliptic Gaudin system.
Appendix~\ref{sec7} collects the elliptic identities used in the proofs.

\section{Spin and multispin Calogero--Moser models }\label{sec2}
\setcounter{equation}{0}

In this Section we recall the type $A_{n-1}$ constructions of classical $r$-matrix structures for the
 spin Calogero-Moser model \cite{BAB1994b,BAB,KBBT}, original spinless Calogero-Moser model \cite{Skl3,BradenSuz}
 and Nekrasov's multispin models of Gaudin type \cite{NekGaudin}. A review on $A_{n-1}$ type
 models can be found in \cite{TZGaudin,TZGaudin2}.

Write $q_{ij}=q_i-q_j$ and let $E_{ij}$ be the matrix units in
${\rm Mat}(n,\mC)$. We use $L_1=L\otimes 1_n$, $L_2=1_n\otimes L$ and
$r_{21}(w,z)=P_{12}r_{12}(w,z)P_{12}$, where $P_{12}$ permutes the two
tensor factors. The functions $\phi$, $f(z,u)=\partial_u\phi(z,u)$ and
$E_1$ are defined in (\ref{ra701}), (\ref{ra704}) and (\ref{ra706}).

\subsection{Spin Calogero--Moser model}
Before reduction the spin matrix $S$ lies on a coadjoint orbit $\mO$ of
${\rm GL}_n$. Its entries Poisson commute with $p_i,q_i$ and satisfy
\beq\label{ra2001}
 \{S_{ij},S_{kl}\}=\de_{il}S_{kj}-\de_{kj}S_{il}\,,
 \qquad \{p_i,q_j\}=\de_{ij}\,.
\eq
For the Hamiltonian (\ref{ra103}) the Lax matrices are
\beq\label{ra2002}
 \begin{aligned}
 L^{\rm spin}_{ij}(z)&=\de_{ij}\bigl(p_i+S_{ii}E_1(z)\bigr)
              +(1-\de_{ij})S_{ij}\phi(z,q_{ij})\,,\quad q_{ij}=q_i-q_j\\
 M^{\rm spin}_{ij}(z)&=(1-\de_{ij})S_{ij}f(z,q_{ij})\,.
 \end{aligned}
\eq
On the unreduced phase space the classical exchange relation reads
\beq\label{ra2004}
 \begin{aligned}
 \{L^{\rm spin}_1(z),L^{\rm spin}_2(w)\}
  =[L^{\rm spin}_1(z)+L^{\rm spin}_2(w),r^{\rm spin}_{12}(z-w)]
   -\sum_{i\ne j}^n(S_{ii}-S_{jj})f(z-w,q_{ij})E_{ij}\otimes E_{ji}\,,
 \end{aligned}
\eq
where the classical dynamical $r$-matrix $r_{12}(z,w)=r_{12}(z-w)$ is as follows:
\beq\label{ra2003}
 r^{\rm spin}_{12}(u)= E_1(u)\sum_{i=1}^n E_{ii}\otimes E_{ii}
       +\sum_{i\ne j}^n\phi(u,q_{ij})E_{ij}\otimes E_{ji}\,,
 \qquad r^{\rm spin}_{21}(-u)=-r^{\rm spin}_{12}(u)\,.
\eq
The unwanted term in (\ref{ra2004}) is equivalently
$-\sum_{i=1}^n S_{ii}\,\partial_{q_i}r^{\rm spin}_{12}(u)$.
The $S_{ii}$ are the moment map components for diagonal conjugation.
On the level $S_{11}=\cdots=S_{nn}=\chi$ this correction vanishes
and (\ref{ra2002}) satisfies the Lax equation. Hamilton's equations
\beq\label{ra20051}
 \begin{aligned}
\dot f=\{H,f\}
 \end{aligned}
\eq
on this level give $\dot S_{ii}=0$ and
\beq\label{ra2005}
 \begin{aligned}
 \dot q_i&=p_i\,,\qquad
 \dot p_i=\sum_{k\ne i}S_{ik}S_{ki}\wp'(q_{ik})\,,\\
 \dot S_{ij}&=\sum_{k\ne i,j}S_{ik}S_{kj}
                 \bigl(\wp(q_{ik})-\wp(q_{kj})\bigr)\,,\qquad i\ne j\,.
 \end{aligned}
\eq
%

\subsection{Rank-one case: reduction to the spinless model}
Take a rank-one orbit with $\tr S=ng$, $g\ne0$. Write $S_{ij}=\xi_i\eta_j$
with $\{\xi_i,\eta_j\}=\de_{ij}$ and
$\{\xi_i,\xi_j\}=\{\eta_i,\eta_j\}=0$. The moment conditions become
$\xi_i\eta_i=g$. For $D={\rm diag}(\xi_1^{-1},\ldots,\xi_n^{-1})$ one has
$(DSD^{-1})_{ij}=\xi_j\eta_j=g$ on this level. The spin quotient is a
point, and (\ref{ra103}) reduces to (\ref{ra101}). The reduced Lax matrix
$L^{\rm CM}=DL^{\rm spin}D^{-1}$ and its $M$-matrix are \cite{Krich}
\beq\label{ra2006}
 \begin{aligned}
 L^{\rm CM}_{ij}(z)&=\de_{ij}\bigl(p_i+gE_1(z)\bigr)
                      +g(1-\de_{ij})\phi(z,q_{ij})\,,\\
 M^{\rm CM}_{ij}(z)&=g\de_{ij}\sum_{k\ne i}\wp(q_{ik})
                      +g(1-\de_{ij})f(z,q_{ij})\,.
 \end{aligned}
\eq
The scalar term $gE_1(z)1_n$ can be removed from $L^{\rm CM}(z)$.
With the canonical particle brackets the reduced exchange relation is
\beq\label{ra2007}
 \{L^{\rm CM}_1(z),L^{\rm CM}_2(w)\}
 =[L^{\rm CM}_1(z),r^{\rm CM}_{12}(z,w)]
 -[L^{\rm CM}_2(w),r^{\rm CM}_{21}(w,z)]\,,
\eq
where
\beq\label{ra2008}
 \begin{aligned}
 r^{\rm CM}_{12}(z,w)={}&\bigl(E_1(z-w)+E_1(w)\bigr)
                        \sum_{i=1}^n E_{ii}\otimes E_{ii}\\
 &+\sum_{i\ne j}^n\phi(z-w,q_{ij})E_{ij}\otimes E_{ji}
  -\sum_{i\ne j}^n\phi(-w,q_{ij})E_{ii}\otimes E_{ji}\,.
 \end{aligned}
\eq
The $z$-independent terms in (\ref{ra2008}) come from the Poisson bracket of $D$
with $L^{\rm spin}$. This $r$-matrix was proposed in \cite{BradenSuz,Skl3}.

\subsection{Nekrasov's multispin Calogero-Moser model}
Nekrasov introduced a Gaudin-type multispin extension of the spin Calogero--Moser model \cite{NekGaudin}.
Let $z_1,\ldots,z_K$ be the marked points on the elliptic curve. The Lax matrix has simple poles at these points and takes the form
  \beq\label{ra221}
  \begin{array}{c}
  \displaystyle{
L^{\hbox{\tiny{spins}}}_{ij}(z)=\delta_{ij}\Big(p_i+\sum\limits_{a=1}^K S^a_{ii}E_1(z-z_a)\Big)+(1-\delta_{ij})\sum\limits_{a=1}^K S^a_{ij}\phi(z-z_a,q_{ij})\,.
 }
 \end{array}
 \eq
The spin part of the phase space is given by the set of variables $S^a_{ij}$, $i,j=1,...,n$, $a=1,\ldots,K$,
and
  \beq\label{ra222}
  \begin{array}{c}
  \displaystyle{
\res\limits_{z=z_a}L^{\hbox{\tiny{spins}}}(z)=S^a\in\MatM\,,\quad a=1,\ldots,K
 }
 \end{array}
 \eq
The Poisson bracket for the unreduced spin variables is the direct sum of $K$ copies of the Lie--Poisson bracket in
 (\ref{ra2001}):
  \beq\label{ra223}
  \begin{array}{c}
  \displaystyle{
\{S^a_{ij}, S^b_{kl}\} = \delta^{ab} ( - S^a_{il}\delta_{kj}+S^a_{kj}\delta_{il} ) \,.
 }
 \end{array}
 \eq
By fixing the levels of the Casimir functions (eigenvalues of all $S^a$) the unreduced phase space
takes the form of a direct product of coadjoint orbits $T^*\mC^n\times\mO^1\times...\times \mO^K$.
The exchange relation for this unreduced model has the
same form as (\ref{ra2004}) for the spin Calogero--Moser model:
  \beq\label{ra224}
  \begin{array}{c}
  \displaystyle{
\{L_1^{\hbox{\tiny{spins}}}(z),L_2^{\hbox{\tiny{spins}}}(w)\}=
[L^{\hbox{\tiny{spins}}}_1(z)+L^{\hbox{\tiny{spins}}}_2(w),r^{\hbox{\tiny{spin}}}_{12}(z-w)]-
  }
  \\ \ \\
  \displaystyle{
-\sum\limits_{k\neq l}^n\sum\limits_{a=1}^K E_{kl}\otimes E_{lk}\Big(S^a_{kk}-S^a_{ll}\Big)f(z-w,q_k-q_l)
 }
 \end{array}
 \eq
 with the same $r$-matrix (\ref{ra2003}). The Cartan subgroup $\mD$ acts on all $S^a$ simultaneously,
 thus providing the set of (moment map) constraints:
  \beq\label{ra225}
  \begin{array}{c}
  \displaystyle{
 \sum\limits_{a=1}^K S^a_{kk}={\rm const}\,,\quad k=1,...,n\,.
 }
 \end{array}
 \eq
Similarly to the spin Calogero-Moser model one should supply
(\ref{ra225}) with some gauge fixation and perform the reduction to the space
$T^*\mC^n\times((\mO^1\times...\times \mO^K)//\mD)$.

In \cite{NekGaudin} this model was described as a Hitchin system \cite{Hit}. That is, the Lax matrix was derived as the Higgs field
on a semistable vector bundle of degree zero over a punctured elliptic curve.

\section{Spin Calogero--Inozemtsev model}\label{sec3}
\setcounter{equation}{0}
Here we recall the Lax representation for the spin elliptic Calogero--Inozemtsev model from \cite{ZDLax}.
Let $A,B\in{\rm Mat}_n$ be spin matrices and put
\begin{equation}\label{ra301}
S=\mats{A}{B}{B}{A}.
\end{equation}
We call the model with distinct $A$ and $B$ the {\em two-spin model}. The reduction $A=B$ gives the {\em one-spin model}.
\begin{equation}\label{ra3011}
  \begin{array}{l}
  A\neq B:\quad {\rm 2-spin\ model}\,,
  \\
  A=B:\quad {\rm 1-spin\ model}\,.
   \end{array}
\end{equation}
Throughout the paper we use notation
\begin{equation}\label{ra3012}
  \begin{array}{l}
  i,j,k=1,\ldots,n\,,\qquad \bar i=i+n\,,\qquad \bar{\bar i}=i\,,
  \\
  q_{ij}=q_i-q_j\,,\qquad q^+_{ij}=q_i+q_j\,.
   \end{array}
\end{equation}
The four parameters $\lambda_a$, $a=0,1,2,3$, are independent constants.
In this section $v(z,q)=v(z,q|\lambda)$, with $v$ defined in
\eqref{ra721}. A prime on $v$ denotes the derivative in its second argument.

\subsection{Two-spin model}
We call the general case $A\neq B$ the two-spin model, since its
spin variables lie on two coadjoint orbits.
Consider the $2n\times2n$ Lax pair
\beq\label{ra302}
\begin{array}{c}
  \displaystyle{
   L^{\hbox{\tiny{2-spin}}}(z) =\sum^{n}_{i,j=1}E_{ij} {L}_{ij}(z)+\sum^{n}_{i,j=1}E_{\bar{i}j}
    {L}_{\bar{i}j}(z)+\sum^{n}_{i,j=1}E_{i\bar{j}}{L}_{i\bar{j}}(z)
    +\sum^{n}_{i,j=1}E_{\bar{i}\bar{j}}{L}_{\bar{i}\bar{j}}(z)
  }
\end{array}
\eq
with entries
\beq\label{ra303}
\begin{array}{c}
  \displaystyle{
    {L}_{ij}(z)=\de_{ij}\left(p_i+A_{ii}E_1(z)\right)
    +(1-\de_{ij})A_{ij}\phi(z,q_{ij})\,,
  }
\end{array}
\eq
\beq\label{ra304}
\begin{array}{c}
  \displaystyle{
    {L}_{i\bar{j}}(z)=\de_{ij}\left(v(z,q_i|\la)+B_{ii}\phi(z,2q_i)\right)
    +(1-\de_{ij})B_{ij}\phi(z,q_{ij}^{+})\,,
  }
\end{array}
\eq
\beq\label{ra305}
\begin{array}{c}
  \displaystyle{
    {L}_{\bar{i}j}(z)=-\de_{ij}\left(v(-z,q_i|\la)+B_{ii}\phi(-z,2q_i)\right)
    -(1-\de_{ij})B_{ij}\phi(-z,q_{ij}^{+})\,,
  }
\end{array}
\eq
\beq\label{ra306}
\begin{array}{c}
  \displaystyle{
    {L}_{\bar{i}\bar{j}}(z)=-\de_{ij}\left(p_i+A_{ii}E_1(-z)\right)
    -(1-\de_{ij})A_{ij}\phi(-z,q_{ij})\,,
  }
\end{array}
\eq
The entries of ${M}^{\hbox{\tiny{2-spin}}}(z)\in \text{Mat}_{2n}$ are
\beq\label{ra307}
\begin{array}{c}
  \displaystyle{
    {M}_{ij}(z)=\de_{ij}A_{ii}\frac{E_1^2(z)-\wp(z)}{2}
    +(1-\de_{ij})A_{ij}f(z,q_{ij})\,,
  }
\end{array}
\eq
\beq\label{ra308}
\begin{array}{c}
  \displaystyle{
    {M}_{i\bar{j}}(z)=\de_{ij}\left(\frac{1}{2}\,v'(z,q_i|\la)+B_{ii}f(z,2q_i)\right)
    +(1-\de_{ij})B_{ij}f(z,q_{ij}^{+})\,,
  }
\end{array}
\eq
\beq\label{ra309}
\begin{array}{c}
  \displaystyle{
    {M}_{\bar{i}j}(z)=\de_{ij}\left(\frac{1}{2}\,v'(-z,q_i|\la)+B_{ii}f(-z,2q_i)\right)
    +(1-\de_{ij})B_{ij}f(-z,q_{ij}^{+})\,,
  }
\end{array}
\eq
\beq\label{ra310}
\begin{array}{c}
  \displaystyle{
    {M}_{\bar{i}\bar{j}}(z)=\de_{ij}A_{ii}\frac{E_1^2(z)-\wp(z)}{2}
    +(1-\de_{ij})A_{ij}f(-z,q_{ij})\,,
  }
\end{array}
\eq
where $v'(z,x)=\p_xv(z,x|\lambda)$.

\paragraph{Hamiltonian and Poisson brackets.}
The Hamiltonian is
\beq\label{ra311}
\begin{array}{c}
  \displaystyle{
H^{\hbox{\tiny{2-spin}}}=\frac12\,\sum_{i=1}^n p_i^2
-\frac12\,\sum_{i\neq j}^n A_{ij}A_{ji}\wp(q_{i}-q_j)
-\frac12\,\sum_{i,j=1}^n B_{ij}B_{ji}\wp(q_{i}+q_j)-
  }
  \\ \ \\
  \displaystyle{
-\frac12\,\sum_{i=1}^n\sum_{a=0}^3
\la_a(\la_a+B_{ii})\wp(q_i+\Om_a)\,.
  }
\end{array}
\eq
%
The spin Poisson brackets are
\beq\label{ra313}
\begin{array}{c}
  \displaystyle{
\{S_{IJ},S_{KL}\}=\de_{IL}S_{KJ}-\de_{KJ}S_{IL}
+\de_{I\bar L}S_{\bar K J}-\de_{\bar K J}S_{I\bar L}\,,
\qquad I,J,K,L=1,\ldots,2n\,,
  }
\end{array}
\eq
where $S_{ij}=S_{\bar i\bar j}=A_{ij}$ and
$S_{i\bar j}=S_{\bar i j}=B_{ij}$. Equivalently,
\beq\label{ra314}
\begin{array}{c}
  \displaystyle{
\{A_{ij},A_{kl}\}=\de_{il}A_{kj}-\de_{kj}A_{il}\,,\qquad
\{A_{ij},B_{kl}\}=\de_{il}B_{kj}-\de_{kj}B_{il}\,,
  }
  \\ \ \\
  \displaystyle{
\{B_{ij},A_{kl}\}=\de_{il}B_{kj}-\de_{kj}B_{il}\,,\qquad
\{B_{ij},B_{kl}\}=\de_{il}A_{kj}-\de_{kj}A_{il}\,,
  }
\end{array}
\eq
with $i,j,k,l=1,\ldots,n$. Together with the canonical brackets
\beq\label{ra315}
\begin{array}{c}
  \displaystyle{
\{p_i,q_j\}=\de_{ij}\,,\qquad
\{p_i,p_j\}=\{q_i,q_j\}=0\,,
  }
\end{array}
\eq
and vanishing mixed brackets between $p_i,q_i$ and $A_{jk},B_{jk}$,
these brackets define the Hamiltonian dynamics
$\frac{d}{dt} *=\{H^{\hbox{\tiny{2-spin}}},*\}$.

Introduce $T^\pm\in{\rm Mat}_{n}$:
\beq\label{ra316}
\begin{array}{c}
  \displaystyle{
    T^+=\frac{A+B}{2}\,,\qquad T^-=\frac{A-B}{2}\,.
  }
\end{array}
\eq
The brackets then become
\beq\label{ra317}
\begin{array}{c}
  \displaystyle{
\{T^\pm_{ij},T^\pm_{kl}\}=\de_{il}T^\pm_{kj}-\de_{kj}T^\pm_{il}
      }
  \\ \ \\
  \displaystyle{
    \{T^-_1,T^+_2\}=0\,.
      }
\end{array}
\eq
The phase space of the two-spin model is
\beq\label{ra318}
\begin{array}{c}
  \displaystyle{
   T^*\mC^{n}\times\Big((\mO^{\hbox{\tiny{$n\!,\!+$}}}\times \mO^{\hbox{\tiny{$n\!,\!-$}}})//\mD\Big)\,,
  }
\end{array}
\eq
where $\mO^{\hbox{\tiny{$n\!,\!\pm$}}}$ are coadjoint orbits
of ${\rm GL}_{n}$, and $\mD={\rm diag}(d_1,...,d_n)$ is its
Cartan subgroup. Reduction by $\mD$ imposes the first-class constraints
\beq\label{ra319}
\begin{array}{c}
  \displaystyle{
    A_{ii}=A_{jj}={\rm const}
  }
\end{array}
\eq
together with gauge-fixing conditions.

\paragraph{Equations of motion.}
For brevity, denote
\beq\label{ra320}
\begin{array}{c}
  \displaystyle{
    w_i=\sum_{a=0}^3\la_a\wp(q_i+\Om_a)\,.
  }
\end{array}
\eq
For $i\ne j$, Hamilton's equations give
\beq\label{ra321}
\begin{array}{c}
  \displaystyle{
\dot A_{ij}=\sum_{k:k\neq i,j}^n A_{ik}A_{kj}
\Big(\wp(q_{ik})-\wp(q_{kj})\Big)+\sum_{k:k\neq i,j}^n B_{ik}B_{kj}
\Big(\wp(q_{ik}^{+})-\wp(q_{kj}^{+})\Big)+
  }
  \\ \ \\
  \displaystyle{
+B_{ij}\Big((B_{jj}-B_{ii})\wp(q_{ij}^{+})
+B_{ii}\wp(2q_i)-B_{jj}\wp(2q_j)+\frac12\,(w_i-w_j)\Big)-(A_{ii}-A_{jj})A_{ij}\wp(q_{ij})\,,
  }
\end{array}
\eq
\beq\label{ra322}
\begin{array}{c}
  \displaystyle{
\dot B_{ij}=\sum_{k:k\neq i,j}^n A_{ik}B_{kj}
\Big(\wp(q_{ik})-\wp(q_{kj}^{+})\Big)+\sum_{k:k\neq i,j}^n B_{ik}A_{kj}
\Big(\wp(q_{ik}^{+})-\wp(q_{kj})\Big)+
  }
  \\ \ \\
  \displaystyle{
+A_{ij}\Big((B_{jj}-B_{ii})\wp(q_{ij})
+B_{ii}\wp(2q_i)-B_{jj}\wp(2q_j)+\frac12\,(w_i-w_j)\Big)-(A_{ii}-A_{jj})B_{ij}\wp(q_{ij}^{+})\,.
  }
\end{array}
\eq
For the diagonal entries,
\beq\label{ra323}
\dot A_{ii}=0\,,
\eq
\beq\label{ra324}
\begin{array}{c}
  \displaystyle{
\dot B_{ii}=\sum_{k:k\neq i}^n
\Big(A_{ik}B_{ki}-B_{ik}A_{ki}\Big)
\Big(\wp(q_{ik})-\wp(q_{ik}^{+})\Big)\,.
  }
\end{array}
\eq
Finally, the particle equations are\footnote{Here $\wp'(x)=\p_x\wp(x)$. In particular, the derivative in
$\wp'(2q_i)$ is with respect to the argument $2q_i$.}
\beq\label{ra325}
\begin{array}{c}
  \displaystyle{
\dot q_i=p_i\,,\qquad i=1,\ldots,n\,,
  }
  \\ \ \\
  \displaystyle{
\dot p_i=\sum_{k:k\neq i}^n
\Big(A_{ik}A_{ki}\wp'(q_{ik})+B_{ik}B_{ki}\wp'(q_{ik}^{+})\Big)
+B_{ii}^2\wp'(2q_i)+\frac12\,\sum_{a=0}^3\la_a(\la_a+B_{ii})\wp'(q_i+\Om_a)\,.
  }
\end{array}
\eq

\paragraph{Lax equation.}
On the unreduced phase space the Lax pair (\ref{ra302})-(\ref{ra310})
satisfies
\beq\label{ra326}
\begin{array}{c}
  \displaystyle{
\dot L^{\hbox{\tiny{2-spin}}}(z)
=[L^{\hbox{\tiny{2-spin}}}(z),M^{\hbox{\tiny{2-spin}}}(z)]
+\hbox{unwanted term}\,,
  }
\end{array}
\eq
where
\beq\label{ra327}
\begin{array}{c}
  \displaystyle{
\hbox{unwanted term}=
  }
  \\ \ \\
  \displaystyle{
=-\frac12\,\sum_{i\neq j}^n
(A_{ii}-A_{jj})A_{ij}E_{ij}
\p_x^2\phi(z,x)\Big|_{x=q_{ij}}-\frac12\,\sum_{i\neq j}^n
(A_{ii}-A_{jj})B_{ij}E_{i\bar j}
\p_x^2\phi(z,x)\Big|_{x=q_{ij}^{+}}+
  }
  \\ \ \\
  \displaystyle{
+\frac12\,\sum_{i\neq j}^n
(A_{ii}-A_{jj})A_{ij}E_{\bar i\bar j}
\p_x^2\phi(-z,x)\Big|_{x=q_{ij}}+
\frac12\,\sum_{i\neq j}^n
(A_{ii}-A_{jj})B_{ij}E_{\bar i j}
\p_x^2\phi(-z,x)\Big|_{x=q_{ij}^{+}}\,.
  }
\end{array}
\eq
The unwanted term vanishes on the constraints
\beq\label{ra328}
A_{11}=\cdots=A_{nn}=\chi\,,\qquad \chi={\rm const}\,,
\eq
which are preserved by (\ref{ra323}). Hence (\ref{ra326}) becomes the usual
Lax equation on this invariant constraint surface.
Verification of the Lax equation (\ref{ra326}) is based on the identities in Appendix A, including
\eqref{ra701}, \eqref{ra705}, \eqref{ra712}, \eqref{ra716}, \eqref{ra719}, \eqref{ra728}.

\subsection{One-spin model}
The condition $A=B$ is equivalent to choosing the zero orbit for $T^-$
in (\ref{ra316}). It is preserved by (\ref{ra321})-(\ref{ra324}), and
the surviving spin variables form a single matrix $A\in{\rm Mat}_n$:
\beq\label{ra501}
A=B=T^+\,,\qquad T^-=0\,,\qquad S=\mats{A}{A}{A}{A}\,.
\eq
The same matrices $r^\pm$ satisfy Theorem~\ref{scalar:theorem} on this Poisson restriction.

\paragraph{Hamiltonian and Poisson brackets.}
The restriction of (\ref{ra311}) on (\ref{ra501}) is
\beq\label{ra502}
\begin{array}{c}
  \displaystyle{
H^{\hbox{\tiny{1-spin}}}=\frac12\,\sum_{i=1}^n p_i^2
-\frac12\,\sum_{i\neq j}^n A_{ij}A_{ji}
\Big(\wp(q_i-q_j)+\wp(q_i+q_j)\Big)-
  }
  \\ \ \\
  \displaystyle{
-\frac12\,\sum_{i=1}^n A_{ii}^2\wp(2q_i)
-\frac12\,\sum_{i=1}^n\sum_{a=0}^3
\la_a(\la_a+A_{ii})\wp(q_i+\Om_a)\,.
  }
\end{array}
\eq
The Poisson structure is the restriction of
(\ref{ra314})--(\ref{ra315}) to $B=A$, with vanishing mixed
spin--particle brackets.
Thus, before the reduction by $\mD$, the spin variables lie on a single
coadjoint orbit $\mO^{\hbox{\tiny{$n$}}}$ of ${\rm GL}_n$, and their Poisson brackets are given by (\ref{ra2001}):
\beq\label{ra5021}
 \{A_{ij},A_{kl}\}=\de_{il}A_{kj}-\de_{kj}A_{il}\,.
\eq
Imposing the first-class constraints
\beq\label{ra503}
A_{11}=\cdots=A_{nn}=\chi\,,\qquad \chi={\rm const}\,,
\eq
and quotienting by the diagonal action of $\mD$ gives the phase space
\beq\label{ra504}
T^*\mC^n\times\Big(\mO^{\hbox{\tiny{$n$}}}//\mD\Big)\,.
\eq

\section{Classical \texorpdfstring{$r$}{r}-matrix structure}\label{sec4}
\setcounter{equation}{0}
%
%
Consider the Poisson brackets \eqref{ra314}--\eqref{ra315} and the
Lax entries \eqref{ra303}--\eqref{ra306}. The moment map constraints are
not imposed in this section.

Set
\beq\label{ra400}
q_{\bar i}=-q_i
\eq
 and define
\beq\label{ra401}
 \mR_{IJ}(u)=
 \begin{cases}
 E_1(u),&I=J,\\[2pt]
 \phi(u,q_I-q_J),&I\ne J,
 \end{cases}
 \qquad
 \mF_{IJ}(u)=
 \begin{cases}
 0,&J=I\ \text{or}\ J=\bar I,\\[2pt]
 f(u,q_I-q_J),&J\ne I,\bar I
 \end{cases}
\eq
The functions $f$ and $v'$ denote derivatives in the second argument,
as in (\ref{ra704}) and (\ref{ra722}). Also,
\beq\label{ra402}
 \chi_i=A_{ii},\qquad \chi_{\bar i}=\chi_i.
\eq
Define a pair of dynamical $r$-matrices by
\beq\label{ra4021}
\begin{aligned}
 r^-_{1'2'}(z,w)=\sum_{I,J=1}^{2n}
       E_{IJ}\otimes E_{JI}\mR_{IJ}(z-w),\qquad
 r^+_{1'2'}(z,w)=\sum_{I,J=1}^{2n}
       E_{IJ}\otimes E_{\bar J\bar I}\mR_{IJ}(z+w)
\end{aligned}
\eq
or equivalently,
\beq\label{ra403}
\begin{aligned}
 r^-_{1'2'}(z,w)
 &=E_1(z-w)\sum_{I=1}^{2n}E_{II}\otimes E_{II}
   +\sum_{\substack{I,J=1\\I\ne J}}^{2n}
       \phi(z-w,q_I-q_J)E_{IJ}\otimes E_{JI},\\
 r^+_{1'2'}(z,w)
 &=E_1(z+w)\sum_{I=1}^{2n}E_{II}\otimes E_{\bar I\bar I}
   +\sum_{\substack{I,J=1\\I\ne J}}^{2n}
       \phi(z+w,q_I-q_J)E_{IJ}\otimes E_{\bar J\bar I}.
\end{aligned}
\eq
The auxiliary spaces $1',2'$ are the two tensor components of ${\rm Mat}_{2n}^{\otimes 2}$.
\begin{theorem}\label{scalar:theorem}
For the spin brackets \eqref{ra314} and canonical brackets \eqref{ra315},
the Lax matrix \eqref{ra302} satisfies
\beq\label{ra405}
\begin{aligned}
 \{L_{1'}(z),L_{2'}(w)\}
 ={}&-\bigl[r^-_{1'2'}(z,w),L_{1'}(z)+L_{2'}(w)\bigr]\\
 &+\bigl[r^+_{1'2'}(z,w),L_{1'}(z)-L_{2'}(w)\bigr]
       -D^{\rm BC}_{1'2'}(z,w)
\end{aligned}
\eq
with the unwanted term
\beq\label{ra404}
\begin{aligned}
 & D^{\rm BC}_{1'2'}(z,w)
 =\sum_{I,J=1}^{2n}\mF_{IJ}(z-w)(\chi_I-\chi_J)
       E_{IJ}\otimes E_{JI}-\sum_{I,J=1}^{2n}\mF_{IJ}(z+w)(\chi_I-\chi_J)
       E_{IJ}\otimes E_{\bar J\bar I}\,.
\end{aligned}
\eq
This statement is valid for the one-spin model (\ref{ra501})-(\ref{ra5021}) as well.
\end{theorem}
\begin{proof}
The proof is by direct calculation using the elliptic identities
of Section~\ref{sec7}.
Using $E_{IJ}E_{KL}=\delta^{JK}E_{IL}$, we write the coefficient of
$E_{IJ}\otimes E_{KL}$ in (\ref{ra405}) as
\beq\label{ra406}
\begin{aligned}
 &\{L_{IJ}(z),L_{KL}(w)\}
 =\delta^{IL}L_{KJ}(w)\mR_{IJ}(z-w)
     +\delta^{JK}L_{IL}(z)\mR_{LJ}(z-w)-\\
 &-\delta^{IL}\mR_{IK}(z-w)L_{KJ}(z)
     -\delta^{JK}\mR_{IJ}(z-w)L_{IL}(w)-\\
 &-\delta^{\bar J K}\mR_{IJ}(z+w)L_{\bar I L}(w)
     +\delta^{I\bar L}\mR_{I\bar K}(z+w)L_{\bar K J}(z)-\\
 &-\delta^{J\bar K}L_{I\bar L}(z)\mR_{\bar L J}(z+w)
     +\delta^{\bar I L}L_{K\bar J}(w)\mR_{IJ}(z+w)-\\
 &-\delta^{IL}\delta^{JK}(\chi_I-\chi_J)\mF_{IJ}(z-w)
     +\delta^{I\bar L}\delta^{J\bar K}(\chi_I-\chi_J)\mF_{IJ}(z+w).
\end{aligned}
\eq
Due to the definitions (\ref{ra301})  and (\ref{ra401}) we have
\beq\label{ra407}
\begin{aligned}
 S_{\bar I\bar J}&=S_{IJ},
 &L_{\bar I\bar J}(z)&=-L_{IJ}(-z),\\
 \mR_{\bar I\bar J}(u)&=-\mR_{IJ}(-u),
 &\mF_{\bar I\bar J}(u)&=\mF_{IJ}(-u).
\end{aligned}
\eq
Up to these symmetries and relabelling of particles, the nontrivial component
 classes can be represented by the following eighteen cases:
\begin{equation*}
\begin{array}{l|l}
 \text{Components}&\text{Conditions}\\ \hline
 (ij,jk),\ (ij,j\bar k),\ (i\bar j,\bar jk),\
                      (i\bar j,\bar j\bar k)&i,j,k\ \text{distinct}\\[2pt]
 (ii,ij),\ (ii,i\bar j),\ (i\bar i,\bar ij),\
                      (i\bar i,\bar i\bar j)&i\ne j\\[2pt]
 (ii,ji),\ (ii,j\bar i),\ (i\bar i,ji),\
                      (i\bar i,j\bar i)&i\ne j\\[2pt]
 (ij,ji),\ (ij,j\bar i),\ (i\bar j,\bar ji)&i\ne j\\[2pt]
 (ii,ii),\ (ii,i\bar i),\ (i\bar i,i\bar i)&
\end{array}
\end{equation*}
Here we denote the coefficient of $E_{IJ}\otimes E_{KL}$ by $(IJ,KL)$.
By the symmetry
$\phi(z,u)=\phi(u,z)$ in (\ref{ra701}) and the derivative formula
(\ref{ra705}), identity (\ref{ra711}) can be written as
\beq\label{ra408}
 \phi(x,u)\phi(y,u)
 =\phi(x+y,u)\bigl(E_1(x)+E_1(y)\bigr)-f(x+y,u).
\eq
This form is convenient for terms with coinciding particle arguments.

Consider an example: the component $(ij,j\bar k)$, with $i,j,k$ distinct.
The left-hand side is
\beq\label{ra409}
\begin{aligned}
 \{L_{ij}(z),L_{j\bar k}(w)\}
 &=\{A_{ij},B_{jk}\}\phi(z,q_{ij})\phi(w,q^+_{jk})=-B_{ik}\phi(z,q_{ij})\phi(w,q^+_{jk}).
\end{aligned}
\eq
The right-hand side of (\ref{ra406}) is
\beq\label{ra410}
 -B_{ik}\Bigl(\phi(z,q^+_{ik})\phi(w-z,q^+_{jk})
                +\phi(z-w,q_{ij})\phi(w,q^+_{ik})\Bigr).
\eq
Expressions (\ref{ra409}) and (\ref{ra410}) coincide by (\ref{ra710})
with $(z_1,z_2,u_1,u_2)=(z,w,q_{ij},q^+_{jk})$, since
$q_{ij}+q^+_{jk}=q^+_{ik}$.

Next, consider the component $(ii,i\bar i)$.
Since $\{A_{ii},B_{ii}\}=0$, the left-hand side is
\beq\label{R:c19}
\begin{aligned}
 &\{L_{ii}(z),L_{i\bar i}(w)\}
 =\{p_i,B_{ii}\phi(w,2q_i)+v(w,q_i)\}=\\
 &~~~~~~~~~~~~=2B_{ii}f(w,2q_i)+v'(w,q_i).
\end{aligned}
\eq
The right-hand side of (\ref{ra406}) is
\beq\label{R:c20}
\begin{aligned}
 &~~~~~~~~~~~~~~~~~~~~~~~~~B_{ii}\Bigl(-\phi(z,2q_i)\phi(w-z,2q_i)
                   -E_1(z-w)\phi(w,2q_i)+\\
 &~~~~~~~~~~~~~~~~~~~~~~~~+\phi(w,2q_i)E_1(z+w)
                   -\phi(z+w,2q_i)\phi(-z,2q_i)\Bigr)-\\
 &\quad-v(z,q_i)\phi(w-z,2q_i)
       -E_1(z-w)v(w,q_i)+v(w,q_i)E_1(z+w)-\phi(z+w,2q_i)v(-z,q_i).
\end{aligned}
\eq
Applying (\ref{ra711}) in the form (\ref{ra408}) with
$(x,y,u)=(z,w-z,2q_i)$ and $(z+w,-z,2q_i)$ gives, respectively,
$f(w,2q_i)-E_1(z)\phi(w,2q_i)$ and
$f(w,2q_i)+E_1(z)\phi(w,2q_i)$ for the two pairs in the
coefficient of $B_{ii}$. Their sum is $2f(w,2q_i)$.
The four boundary terms give $v'(w,q_i)$ by (\ref{ra730}) with
$(x,y,u)=(z,w,q_i)$, using (\ref{ra707}) and (\ref{ra725}).
Thus (\ref{R:c19}) and (\ref{R:c20}) coincide.

The rest of the components are verified in a similar fashion.
\end{proof}

On $A_{11}=\cdots=A_{nn}=\chi$ the correction
$D^{\rm BC}$ vanishes. For $I_k(z)=k^{-1}\tr L^k(z)$, taking traces of
the commutator relation gives
\beq\label{ra411}
  \begin{array}{c}
  \displaystyle{
\{I_k(z),I_l(w)\}=0\,,\qquad I_k(z)=k^{-1}\tr L^k(z)\,.
 }
 \end{array}
\eq
The generating functions of Hamiltonians $I_k(z)$ are invariant under simultaneous diagonal conjugation,
so they descend to commuting functions on the Hamiltonian quotient.
This establishes involutivity.

\section{Reduction to the spinless Calogero--Inozemtsev model}\label{sec5}
\setcounter{equation}{0}

\subsection{Rank-one reduction}\label{n1:rankone}

To obtain the spinless model, take a rank-one orbit of $A$:
\beq\label{ra505}
 A_{ij}=\xi_i\eta_j,\qquad \tr A=ng,\qquad
 \{\xi_i,\eta_j\}=\delta_{ij},\qquad
 \{\xi_i,\xi_j\}=\{\eta_i,\eta_j\}=0.
\eq
All mixed brackets with $p_i,q_i$ vanish. The moment map constraints are
\beq\label{ra506}
 A_{ii}=\xi_i\eta_i=g,\qquad i=1,\ldots,n.
\eq
For $g\ne0$, all $\xi_i$ are nonzero.
The diagonal transformation
\beq\label{ra507}
 D={\rm diag}(\xi_1^{-1},\ldots,\xi_n^{-1}),\qquad
 G=1_2\otimes D,\qquad
 (DAD^{-1})_{ij}=\xi_j\eta_j
\eq
sets every spin entry to $g$ on (\ref{ra506}).
After subtracting the scalar spectral term, the reduced Lax matrix is
\beq\label{ra508}
 L(z)=\left.G L^{\hbox{\tiny{1-spin}}}(z)G^{-1}
                  \right|_{A_{ii}=g}-gE_1(z)1_{2n}.
\eq
The duplication identity (\ref{ra719}) gives
\beq\label{ra509}
 v(z,q|\la)+g\phi(z,2q)=v(z,q|\la+g/2).
\eq
Writing $v(z,q)=v(z,q|\la+g/2)$, with the shift understood
componentwise, we obtain the Lax matrix for the Calogero--Inozemtsev system introduced by Takasaki
\cite{Ta}:
\beq\label{ra510}
 \begin{array}{c}
  \displaystyle{
 L^{\hbox{\tiny{CI}}}_{ij}(z)=\delta_{ij}p_i+g(1-\delta_{ij})\phi(z,q_{ij}),
 \qquad
 L^{\hbox{\tiny{CI}}}_{i\bar j}(z)=\delta_{ij}v(z,q_i)
                         +g(1-\delta_{ij})\phi(z,q^+_{ij}),
 }
\\ \ \\
 \displaystyle{
 L^{\hbox{\tiny{CI}}}_{\bar i j}(z)=-\delta_{ij}v(-z,q_i)
                         -g(1-\delta_{ij})\phi(-z,q^+_{ij}),
 \qquad
 L^{\hbox{\tiny{CI}}}_{\bar i\bar j}(z)=-\delta_{ij}p_i
                         -g(1-\delta_{ij})\phi(-z,q_{ij}).
  }
 \end{array}
\eq
Its Hamiltonian is
\beq\label{ra511}
\begin{aligned}
 H^{\hbox{\tiny{CI}}}={}&\frac12\sum_{i=1}^n p_i^2
 -g^2\sum_{i<j}^n\bigl(\wp(q_{ij})+\wp(q^+_{ij})\bigr)-\frac12\sum_{i=1}^n\sum_{a=0}^3
              (\la_a+g/2)^2\wp(q_i+\Om_a).
\end{aligned}
\eq
For the spinless $BC_n$ Sutherland system with three independent
 coupling constants, a $2n\times 2n$ Lax representation in the
 hyperbolic case follows from reduction on $\mathrm{SU}(n,n)$
 \cite{Feher1}. In the trigonometric case, Feh\'er and G\"orbe
 obtained an explicit matrix of the same size by reduction of
 $T^*\mathrm{U}(2n)$ \cite{FeherGorbeBC}.

\subsection{The reduced \texorpdfstring{$M$}{M}-matrix}
On the rank-one moment level, the spin equation reduces to
\begin{equation}\label{ra512}
\dot A_{ij}=(a_i-a_j)A_{ij},\qquad
 a_i=g\sum_{k\ne i}\bigl(\wp(q_{ik})+\wp(q^+_{ik})\bigr)
       +g\wp(2q_i)+\frac12\sum_{a=0}^3\lambda_a\wp(q_i+\Omega_a).
\end{equation}
Indeed, substitute $A_{ij}=g\xi_i/\xi_j$ and $B=A$ in
\eqref{ra321}; the omitted $k=i,j$ terms cancel by the evenness of $\wp$.
Choose the common rescaling of $\xi$ so that $\dot\xi_i/\xi_i=a_i$.
Then $-\dot GG^{-1}=\operatorname{diag}(a_1,\ldots,a_n,a_1,\ldots,a_n)$.
For the convention $\dot L=[L,M]$, the reduced pair is
\begin{equation}\label{ra513}
L^{\hbox{\tiny{CI}}}(z)=GL^{\hbox{\tiny{1-spin}}}(z)G^{-1}-gE_1(z)1_{2n},\qquad
M^{\hbox{\tiny{CI}}}(z)=GM^{\hbox{\tiny{1-spin}}}(z)G^{-1}-\dot GG^{-1}-gm(z)1_{2n}\,.
\end{equation}
The scalar subtractions preserve the Lax equation. Differentiating
\eqref{ra509} gives
  \beq\label{ra5131}
  \begin{array}{c}
  \displaystyle{
\tfrac12v'(z,q|\lambda)+gf(z,2q)=\tfrac12v'(z,q|\lambda+g/2).
 }
 \end{array}
 \eq
Consequently, with $v(z,q)=v(z,q|\lambda+g/2)$, the reduced entries are
\begin{equation}\label{ra514}
\begin{aligned}
M^{\hbox{\tiny{CI}}}_{ij}(z)=\delta_{ij}a_i+g(1-\delta_{ij})f(z,q_{ij}),\qquad
M^{\hbox{\tiny{CI}}}_{i\bar j}(z)=\tfrac12\delta_{ij}v'(z,q_i)+g(1-\delta_{ij})f(z,q^+_{ij}),
\\
M^{\hbox{\tiny{CI}}}_{\bar i j}(z)=\tfrac12\delta_{ij}v'(-z,q_i)+g(1-\delta_{ij})f(-z,q^+_{ij}),\qquad
M^{\hbox{\tiny{CI}}}_{\bar i\bar j}(z)=\delta_{ij}a_i+g(1-\delta_{ij})f(-z,q_{ij})\,.
\end{aligned}
\end{equation}
By \eqref{ra720}, the diagonal coefficient can also be written as
  \beq\label{ra5141}
  \begin{array}{c}
  \displaystyle{
a_i=g\sum_{k\ne i}\bigl(\wp(q_{ik})+\wp(q^+_{ik})\bigr)
+\frac12\sum_{a=0}^3(\lambda_a+g/2)\wp(q_i+\Omega_a)\,.
 }
 \end{array}
 \eq
Together with \eqref{ra510}, these entries satisfy $\dot L=[L,M]$
for the Hamiltonian \eqref{ra511}. In particular, $a_i$ comes from the
time derivative of the gauge transformation. This recovers Takasaki’s Lax pair\cite{Ta}.
Let us also mention a root-type Lax representation for
the same five-parameter system \cite{BS}.

\subsection{Classical \texorpdfstring{$r$}{r}-matrix}\label{R:sr62}
Use the matrices $r^\pm$ defined in \eqref{ra403}. They satisfy
$r^-_{2'1'}(w,z)=-r^-_{1'2'}(z,w)$ and
$r^+_{2'1'}(w,z)=r^+_{1'2'}(z,w)$.
Thus \eqref{ra405} has the standard linear $r$-matrix form on the moment level.
Since $\{G_{1'},G_{2'}\}=0$, the gauge transformation (\ref{ra508})
acts on the $r$-matrix as
\beq\label{ra515}
\begin{aligned}
 r_{1'2'}(z,w)=G_{1'}G_{2'}
   \bigl(r^-_{1'2'}(z,w)-r^+_{1'2'}(z,w)\bigr)
      G_{1'}^{-1}G_{2'}^{-1}
 -G_{2'}\{G_{1'},L^{\hbox{\tiny{1-spin}}}_{2'}(w)\}
      G_{1'}^{-1}G_{2'}^{-1}.
\end{aligned}
\eq
The brackets are computed before imposing (\ref{ra506}); on this level
$D^{\rm BC}=0$. Conjugation by $G_{1'}G_{2'}$ leaves both
$r^\pm$ unchanged. Using $\{\xi_i,A_{jk}\}=\delta_{ik}\xi_j$, we find
\beq\label{ra516}
\begin{aligned}
 &r^0_{1'2'}(w)
 =-G_{2'}\{G_{1'},L^{\hbox{\tiny{1-spin}}}_{2'}(w)\}
                  G_{1'}^{-1}G_{2'}^{-1}=\sum_{I,J=1}^{2n}\mR_{IJ}(w)
       \bigl(E_{JJ}+E_{\bar J\bar J}\bigr)\otimes
       E_{IJ}=\\
 &=E_1(w)\sum_{I=1}^{2n}
   \bigl(E_{II}+E_{\bar I\bar I}\bigr)\otimes E_{II}+\sum_{\substack{I,J=1\\I\ne J}}^{2n}
   \phi(w,q_I-q_J)
   \bigl(E_{JJ}+E_{\bar J\bar J}\bigr)\otimes E_{IJ}.
\end{aligned}
\eq
In this way we obtained the following result.
\begin{theorem}\label{R:prop6}
The Lax matrix (\ref{ra510}) with the Poisson brackets (\ref{ra315})
satisfies
\beq\label{ra517}
 \{L^{\hbox{\tiny{CI}}}_{1'}(z),L^{\hbox{\tiny{CI}}}_{2'}(w)\}
   =[L^{\hbox{\tiny{CI}}}_{1'}(z),r_{1'2'}(z,w)]-[L^{\hbox{\tiny{CI}}}_{2'}(w),r_{2'1'}(w,z)],
\eq
where
\beq\label{ra518}
 r_{1'2'}(z,w)=r^-_{1'2'}(z,w)-r^+_{1'2'}(z,w)+r^0_{1'2'}(w),
\eq
and the three terms are given by (\ref{ra403}) and
(\ref{ra516}).
\end{theorem}
In  \cite{PusztaiR} Pusztai constructed a dynamical $r$-matrix for the hyperbolic $BC_n$
 Sutherland system with three independent coupling constants. Theorem~\ref{R:prop6}
 gives an explicit elliptic $r$-matrix with two spectral parameters for
 Takasaki's Lax matrix with all five independent coupling constants.

\section{Integrability}\label{sec6}
\setcounter{equation}{0}

\subsection{Number of independent Hamiltonians}

Fix the coadjoint orbits of $T^+$ and $T^-$ in \eqref{ra318} and denote their
dimensions by $d_+$ and $d_-$. For the one-spin model \eqref{ra504} we set
$T^-=0$ and $d_-=0$. On these orbits $\chi=\tr A/n$ is fixed. At a point
where only scalar diagonal matrices stabilize the spins, the effective
diagonal group has dimension $n-1$.
We impose \eqref{ra319} and take the quotient by this group.
The resulting phase space $\mathcal M_{\rm red}$ has complex dimension
\beq\label{ra6001}
 \begin{array}{c}
  \displaystyle{
  \dim \mathcal M_{\rm red}^{\hbox{\tiny{2-spin}}}
  =2n+d_++d_--2(n-1)=2+d_++d_-\,.
  }
 \end{array}
\eq
For the 1-spin model we have a single orbit of dimension $d$, and
\beq\label{ra60011}
 \begin{array}{c}
  \displaystyle{
  \dim \mathcal M_{\rm red}^{\hbox{\tiny{1-spin}}}
  =2n+d-2(n-1)=2+d\,.
  }
 \end{array}
\eq
For generic ${\rm GL}_n$ coadjoint orbits, the orbit dimensions are
\beq\label{ra60012}
 \begin{array}{c}
  \displaystyle{
  {\rm generic\ orbit:}\quad d_-=d_+=d=n(n-1)\,.
  }
 \end{array}
\eq
 Consider the Lax matrix $L^{\hbox{\tiny{2-spin}}}(z)$ (\ref{ra302}) or $L^{\hbox{\tiny{1-spin}}}(z)$
(\ref{ra302}) with $A=B$. Expand its characteristic polynomial
 in $x$ and in Laurent series at
$z=0$, and denote the indicated coefficients by
\beq\label{ra6002}
 \begin{array}{c}
  \displaystyle{
  H_{k,\ell}=C_{x^{2k-\ell}z^{-\ell}}\det(x1_{2n}-L(z))\,,
  \qquad 0\le k<n\,,\qquad 0\le\ell\le 2k\,.
  }
 \end{array}
\eq
The reduced Lax equation \eqref{ra326}, \eqref{ra328} makes these
coefficients first integrals. They are invariant under diagonal conjugation
and Poisson commute by \eqref{ra411}.

\begin{theorem}\label{th6}
On the smooth reductions of regular spin orbits, the functions $H_{k,0}$, $0\le k<n$, together
with $H_{k,\ell}$ for $2\le\ell\le 2k$ in the two-spin model and
$2\le\ell\le k$ in the one-spin model, form complete families of
generically independent commuting first integrals. Their numbers are
\beq\label{ra6003}
 \begin{array}{c}
  \displaystyle{
  N_{\text{2-spin}}=n+\sum_{k=1}^{n-1}(2k-1)=n^2-n+1\,,\qquad
  N_{\text{1-spin}}=n+\sum_{k=1}^{n-1}(k-1)=\frac{n(n-1)}{2}+1\,.
  }
 \end{array}
\eq
In either family $H_{n-1,0}$ can be replaced by the Hamiltonian
\eqref{ra311} or \eqref{ra502}, respectively.
\end{theorem}
The theorem is proved by
assigning weight $j$ to $p_j$ and weight zero to the spins and positions of particles.
Then one should compute the highest weights of $H_{k,\ell}$.
 We defer the full proof to a subsequent paper treating a more general case.

For a choice of non-generic orbits the number of independent integrals is
\beq\label{ra6008}
 \begin{array}{c}
  \displaystyle{
  1+\frac{d_++d_-}{2}=\frac12\dim\mathcal M_{\rm red}^{\hbox{\tiny{2-spin}}}\,,
  \qquad
  1+\frac{d}{2}=\frac12\dim\mathcal M_{\rm red}^{\hbox{\tiny{1-spin}}}\,.
  }
 \end{array}
\eq
For the one-spin rank-one orbit of Section~\ref{n1:rankone},
$d_+=2(n-1)$ and $d_-=0$, so the $n$ integrals $H_{k,0}$ already
form a complete family. If both spin matrices $T^\pm$ are scalar,
the spin orbits are points and the diagonal group acts trivially.
The reduced phase space then has dimension $2n$, and the same $n$
functions are independent.

Together with (\ref{ra411}), Theorem \ref{th6} proves Liouville integrability of 1-spin and 2-spin models.

\subsection{Reduction of the four-point elliptic Nekrasov-Gaudin model}

It was shown in  \cite{Z04} that ${\rm BC}_1$ Calogero-Inozemtsev system
is obtained by $\mZ_2$ reduction from four-spin Nekrasov's Gaudin model (\ref{ra221})-(\ref{ra223})
in the ${\rm gl}_2$ case with four marked points at four half-periods $\Omega_a$ (\ref{ra717}).
Here we describe similar construction for ${\rm gl}_{2n}$ models on a degree-zero bundle of rank $2n$.

Consider the Lax matrix (\ref{ra221}) of the size $2n\times 2n$ with four poles at half-periods $\Om_a$:
  \beq\label{ra601}
  \begin{array}{c}
  \displaystyle{
\mL^{\hbox{\tiny{spins}}}_{IJ}(z)=
 }
 \\
  \displaystyle{
=\delta_{IJ}\Big(P_I+\sum\limits_{a=0}^3 \mS^a_{II}\bigl(E_1(z+\Om_a)+2\pi\imath\,\p_\tau\Om_a\bigr)\Big)
+(1-\delta_{IJ})\sum\limits_{a=0}^3 \mS^a_{IJ}\vf_a(q_I-q_J, z+\Om_a)\,,
 }
 \end{array}
 \eq
where $I,J=1,...,2n$ and the functions $\vf_a$ are (\ref{ra718}). Its form slightly differs from (\ref{ra221}).
Let us first comment on exact matching between (\ref{ra601}) and (\ref{ra221}).
Since $2\Om_a$ is a period, the poles are at $z=\Om_a$ on the elliptic
curve. The quasiperiodicity of $\phi$ and $E_1$ gives
\beq\label{ra602}
 \begin{array}{c}
  \displaystyle{
 \vf_a(u,z+\Om_a)
  =e^{2\pi\imath u\,\p_\tau\Om_a}\phi(z+\Om_a,u)
   =e^{-2\pi\imath u\,\p_\tau\Om_a}\phi(z-\Om_a,u)\,,
   }
   \\ \ \\
   \displaystyle{
 E_1(z+\Om_a)+2\pi\imath\,\p_\tau\Om_a
  =E_1(z-\Om_a)-2\pi\imath\,\p_\tau\Om_a\,.
  }
 \end{array}
\eq
In particular, if $S^a=\res_{z=\Om_a}\mL^{\hbox{\tiny{spins}}}(z)$
and $p_I$ denotes the momentum in \eqref{ra221}, the change of variables
from \eqref{ra221} to \eqref{ra601} is
\beq\label{ra603}
 \mS^a_{IJ}=e^{2\pi\imath(q_I-q_J)\p_\tau\Om_a}S^a_{IJ}\,,\qquad
 P_I=p_I+2\pi\imath\sum_{a=0}^3(\p_\tau\Om_a)S^a_{II}\,.
\eq
We use the pairing $\tfrac12\tr(UV)$ on $\mathfrak{gl}_{2n}$ and the
same factor $\tfrac12$ in the cotangent symplectic form. Thus the
canonical bracket and the spin bracket \eqref{ra223} acquire a factor
of two. In the variables of \eqref{ra601} they read
\beq\label{ra604}
 \begin{aligned}
 \{P_I,q_J\}_{\rm G}&=2\delta_{IJ}\,,\\
 \{\mS^a_{IJ},\mS^b_{KL}\}_{\rm G}
    &=2\delta_{ab}\bigl(\delta_{IL}\mS^a_{KJ}
                         -\delta_{KJ}\mS^a_{IL}\bigr)\,.
 \end{aligned}
\eq
All mixed particle--spin brackets vanish. Indeed,
$\{S^a_{II},\mS^a_{JK}\}_{\rm G}
=2(\delta_{IK}-\delta_{IJ})\mS^a_{JK}$, so the spin term in $P_I$
cancels the bracket of $p_I$ with the exponential in \eqref{ra603}.
The diagonal reduction \eqref{ra225} is taken at
$\sum_{a=0}^3\mS^a_{II}=0$ for every $I$.

\paragraph{Involution.} With $\bar i=i+n$ as in \eqref{ra3012}, define the involution by
\beq\label{ra605}
 C=\begin{pmatrix}0&1_n\\1_n&0\end{pmatrix}\,,\qquad
 q_I\longmapsto-q_{\bar I}\,,\qquad
 P_I\longmapsto-P_{\bar I}\,,\qquad
 \mS^a\longmapsto C\mS^a C\,.
\eq
It preserves \eqref{ra604} and the diagonal moment level. By
\eqref{ra602} and the oddness identities \eqref{ra701}, \eqref{ra707},
\beq\label{ra606}
 \begin{aligned}
 \vf_a(-u,-z+\Om_a)&=-\vf_a(u,z+\Om_a)\,,\\
 E_1(-z+\Om_a)+2\pi\imath\,\p_\tau\Om_a
   &=-\bigl(E_1(z+\Om_a)+2\pi\imath\,\p_\tau\Om_a\bigr)\,.
 \end{aligned}
\eq
Hence \eqref{ra605} is generated by
 \beq\label{ra6061}
 \begin{array}{c}
  \displaystyle{
\mL^{\hbox{\tiny{spins}}}(z)\longmapsto -C\mL^{\hbox{\tiny{spins}}}(-z)C\,.
  }
 \end{array}
 \eq
On its fixed set
\beq\label{ra607}
 q_{\bar i}=-q_i\,,\qquad P_{\bar i}=-P_i\,,\qquad [C,\mS^a]=0\,.
\eq
%
Restriction to the fixed locus of the involution (\ref{ra6061}) leaves spin degrees of freedom $\mS^a$, $a=1,2,3$ at the three nonzero half-periods.
For example, the fixed point set of $\mS^1$ is
 \beq\label{ra6071}
 \begin{array}{c}
\displaystyle
\mathcal S^1=
\begin{pmatrix}
U&V\\
V&U
\end{pmatrix},\qquad U,V\in\operatorname{Mat}_n\,.
 \end{array}
 \eq
The pair of matrices $U,V$ defines a pair of ${\rm GL}_n$ orbits similarly to (\ref{ra316})-(\ref{ra317}).
By choosing these orbits through $U=0$ and $V=\bar\lambda_1 1_n$, all spin variables become fixed.
The same argument for $a=2,3$ gives
\beq\label{ra609}
\displaystyle{
 \mS^a=\bar\lambda_a C\,,\qquad a=1,2,3\,.
 }
\eq
Here we use the constants $\bar\lambda_a$ which are given by \eqref{ra724} with $\nu=\lambda$.
The reason for this choice is to reproduce the Lax matrix of the 2-spin model (\ref{ra302})-(\ref{ra306}).
The latter contains the functions $v$ giving the only input into residues at $z=\Om_a$, $a=1,2,3$.
We take into account
\beq\label{ra608}
 v(z,q\mid\lambda)=\sum_{a=0}^3\bar\lambda_a\vf_a(2q,z+\Om_a)\,,
 \qquad
 \res_{z=\Om_a}v(z,q\mid\lambda)
   =\bar\lambda_a e^{-4\pi\imath q\,\p_\tau\Om_a}\,.
\eq
At $z=0$, in terms of the spin matrix $S$ \eqref{ra301} we have
\beq\label{ra610}
 \mS^0=S+\bar\lambda_0 C-\chi 1_{2n}
 =\begin{pmatrix}
 A-\chi 1_n&B+\bar\lambda_0 1_n\\
 B+\bar\lambda_0 1_n&A-\chi 1_n
 \end{pmatrix}\,,\qquad \chi=\frac1n\tr A\,.
\eq
On the two eigenspaces of $C$ the restrictions of $\mS^0$ are
\beq\label{ra611}
 \left.\mS^0\right|_{\ker(C\mp 1_{2n})}
     =2T^\pm+(\pm\bar\lambda_0-\chi)1_n\,,\qquad
 T^\pm=\tfrac12(A\pm B)\,.
\eq
Choose $T^+$ and $T^-$ on the two prescribed $\mathrm{GL}_n$ orbits
and take the $\mathrm{GL}_{2n}$ orbit through the direct sum of the
blocks in \eqref{ra611}. On the fixed component through this point
the two blocks run independently over their respective orbits.
%
\begin{proposition}\label{gdn:p1}
On the component \eqref{ra607}, \eqref{ra609}--\eqref{ra611}, the
diagonal reduction gives the phase space \eqref{ra318}. The Lax matrix
of the two-spin model is
\beq\label{ra612}
 L^{\hbox{\tiny{2-spin}}}(z)
  =\left.\mL^{\hbox{\tiny{spins}}}(z)\right|_{\rm red}
     +\chi E_1(z)1_{2n}\,.
\eq
The zero orbit $T^-=0$ gives the one-spin Lax matrix for any orbit of
$T^+$.
\end{proposition}
The proof is by straightforward calculation.

For the spinless Calogero-Inozemtsev system of arbitrary rank, Argyres, Chalykh and L\"u described
the spectral involution $(z,x)\mapsto(-z,-x)$, (\ref{ra605}) and the residue conjugacy classes and interpreted
the system as a Hitchin system on the four-punctured sphere \cite{ACL}.
Here we construct a fixed component of the four-point elliptic ${\rm gl}_{2n}$ Gaudin model
on which the two blocks of the residue at the origin vary on prescribed $\mathrm{GL}_n$ coadjoint orbits.

\paragraph{The quadratic Hamiltonian.}
On the moment map level the even part of the quadratic Gaudin
spectral invariant can be defined as
\beq\label{ra615}
 \begin{aligned}
 H^{\hbox{\tiny{G}}}=\frac18\tr\Bigl(
       \bigl(\mL^{\hbox{\tiny{spins}}}(z)\bigr)^2
      +\bigl(\mL^{\hbox{\tiny{spins}}}(-z)\bigr)^2\Bigr)
 -\frac14\sum_{a=0}^3\tr\bigl((\mS^a)^2\bigr)\wp(z+\Om_a)\,.
 \end{aligned}
\eq
Direct evaluation shows that
\beq\label{ra619}
 \left.H^{\hbox{\tiny{G}}}\right|_{\rm red}=H^{\hbox{\tiny{2-spin}}}\,,
\eq
with the normalization of \eqref{ra311}. Setting $T^-=0$ gives the
one-spin Hamiltonian \eqref{ra502}.


To summarize, the reduction of Nekrasov's four-point elliptic Gaudin system
\cite{NekGaudin} identifies the two-spin Calogero--Inozemtsev model
with the restriction of the Hitchin system to the fixed
component specified in Proposition~\ref{gdn:p1}.
We expect the
Weyl quotient\footnote{That is the factor of the phase space by
the Weyl group $W(BC_n)=(\mathbb Z/2\mathbb Z)^n\rtimes S_n$ of ${\rm BC}_n$ root system.}
 of the elliptic two-spin phase space to be algebraically completely integrable for generic semisimple
residues of the prescribed types.
We will discuss this question in a subsequent paper.

\appendix
\section{Appendix: elliptic functions}\label{sec7}
\def\theequation{A.\arabic{equation}}
\setcounter{equation}{0}
We fix the elliptic modulus $\tau$. The scalar functions and identities
used in the main text are collected here in the normalization of \cite{MumI,MumII,Weil}.

 \beq\label{ra701}
  \begin{array}{l}
  \displaystyle{
 \phi(z,u)=\frac{\vth'(0)\vth(z+u)}{\vth(z)\vth(u)}=\phi(u,z)\,,\quad\res\limits_{z=0}\phi(z,u)=1\,,
 \quad \phi(-z, -u) = -\phi(z, u)\,,
 }
 \end{array}
 \eq
where $\vth(z)$ is the first Jacobi theta function:
 \beq\label{ra702}
 \begin{array}{c}
  \displaystyle{
\vth(z)=\vth(z,\tau)\equiv-\theta{\left[\begin{array}{c}
1/2\\1/2
\end{array}
\right]}(z|\, \tau )\,,
 }
 \end{array}
 \eq
\beq\label{ra703}
 \begin{array}{c}
  \displaystyle{
\theta{\left[\begin{array}{c}
a\\b
\end{array}
\right]}(z|\, \tau ) =\sum_{j\in \mZ}\exp\left(2\pi\imath(j+a)^2\frac\tau2
+2\pi\imath(j+a)(z+b)\right)\,,\quad {\rm Im}(\tau)>0\,,
}
 \end{array}
 \eq
Here $\tau$ is the modulus of the elliptic curve
$\mC/(\mZ+\tau\mZ)$, with ${\rm Im}(\tau)>0$.

The partial derivative
\beq\label{ra704}
\begin{array}{l}
\displaystyle{
f(z,u) = \partial_u \phi(z,u)
}
\end{array}
\eq
equals
\beq\label{ra705}
\begin{array}{c} \displaystyle{
    f(z, u) = \phi(z, u)(E_1(z + u) - E_1(u)), \qquad f(-z, -u) = f(z, u)\,,
}\end{array}\eq
where $E_1(z)$ is the first Eisenstein function. The first and second
Eisenstein functions are defined by
\beq\label{ra706}
\begin{array}{c} \displaystyle{
    E_1(z)=\frac{\vth'(z)}{\vth(z)}=\zeta(z)+\frac{z}{3}\,\frac{\vth'''(0)}{\vth'(0)}\,,
    \quad E_2(z) = - \partial_z E_1(z) = \wp(z) - \frac{\vartheta'''(0) }{3\vartheta'(0)}\,,
}\end{array}\eq
\beq\label{ra707}
\begin{array}{c}
 \displaystyle{
    E_1(- z) = -E_1(z)\,, \quad E_2(-z) = E_2(z)\,,
}\end{array}
\eq
where $\wp(z)$ and $\zeta(z)$ are the Weierstrass functions.
The local expansion of $\phi(z,u)$ near $z=0$ is
  \beq\label{ra708}
  \begin{array}{c}
  \displaystyle{
\phi(z,u)=\frac{1}{z}+E_1(u)+z\,\frac{E_1^2(u)-\wp(u)}2+O(z^2)\,,
\qquad
E_1(u)=\frac{1}{u}+\frac{u}{3}\,\frac{\vth'''(0)}{\vth'(0)}+O(u^3)\,.
 }
 \end{array}
 \eq
Therefore,
  \beq\label{ra709}
  \begin{array}{c}
  \displaystyle{
 f(0,q)=-E_2(q)\,.
 }
 \end{array}
 \eq
The calculations rely on the addition formula
\beq\label{ra710}
  \begin{array}{c}
  \displaystyle{
  \phi(z_1, u_1) \phi(z_2, u_2) = \phi(z_1, u_1 + u_2) \phi(z_2 - z_1, u_2)
  + \phi(z_2,u_1 + u_2) \phi(z_1 - z_2, u_1)\,.
 }
 \end{array}
 \eq
This is the scalar associative Yang--Baxter equation (the Fay identity).
We also use the following identities:
\beq\label{ra711}
  \begin{array}{c}
  \displaystyle{
 \phi(z,u_1)\phi(z,u_2)=\phi(z,u_1+u_2)\Big(E_1(z)+E_1(u_1)+E_1(u_2)-E_1(z+u_1+u_2)\Big)\,,
 }
 \end{array}
 \eq
\beq\label{ra712}
  \begin{array}{c}
  \displaystyle{
  \phi(z, u_1) f(z,u_2)-\phi(z, u_2) f(z,u_1)=\phi(z,u_1+u_2)\Big(\wp(u_1)-\wp(u_2)\Big)=
 }
 \\ \ \\
   \displaystyle{
 =\phi(z,u_1+u_2)\Big(E_2(u_1)-E_2(u_2)\Big)=\phi(z,u_1+u_2)\Big(f(0,u_2)-f(0,u_1)\Big)\,.
 }
 \end{array}
 \eq
\beq\label{ra713}
  \begin{array}{c}
  \displaystyle{
  \phi(z, u) \phi(z, -u) = \wp(z)-\wp(u)=E_2(z)-E_2(u)\,,
 }
 \end{array}
 \eq
\beq\label{ra714}
  \begin{array}{c}
  \displaystyle{
  \phi(z, u) f(z, -u)-\phi(z, -u) f(z, u)=\wp'(u)\,.
 }
 \end{array}
 \eq
Define the function
\beq\label{ra715}
\begin{array}{c}
\displaystyle{
    m(x)=\frac{E_1^2(x)-\wp(x)}{2}\,.
}
\end{array}
\eq
This function appears in the expansion (\ref{ra708}). It satisfies
\beq\label{ra716}
\begin{array}{c}
\displaystyle{
    \phi (z, u) m(z) - E_1 (z) f(z, u) -
     \phi(z, u) \wp(u) =- \frac{1}{2}\, \partial^2_u \phi(z, u)\,,
}\end{array}\eq

Define the half-periods
 \beq\label{ra717}
 \begin{array}{c}
  \displaystyle{
 \Om_0=0\,,\quad\Om_1=\frac{1}{2}\,,\quad\Om_2=\frac{1+\tau}{2}\,,\quad\Om_3=\frac{\tau}{2}\,,
  }
 \end{array}
\eq
 and
 \beq\label{ra718}
 \begin{array}{c}
  \displaystyle{
 \vf_{0}(z,\hbar)=\phi(z,\hbar)\,,\qquad\vf_{1}(z,\hbar+\Om_1)=\phi(z,\Om_1+\hbar)\,,
 }
 \\ \ \\
  \displaystyle{
 \vf_{2}(z,\hbar+\Om_2)=e^{\pi\imath z}\phi(z,\Om_2+\hbar)\,,\qquad\vf_{3}(z,\hbar+\Om_3)
 =e^{\pi\imath z}\phi(z,\Om_3+\hbar)\,.
 }
  \end{array}
 \eq

The functions introduced above are related by the linear transformation
  \beq\label{ra719}
 \begin{array}{c}
  \left(\begin{array}{c}
 \vf_{0}(2z,u+\Om_0)
 \\
  \vf_{1}(2z,u+\Om_1)
 \\
  \vf_{2}(2z,u+\Om_2)
 \\
  \vf_{3}(2z,u+\Om_3)
 \end{array}\right)
 =
   \displaystyle{\frac12\,}
 \left(\begin{array}{cccc}
 1 & 1 & 1 & 1
 \\
  1 & 1 & -1 & -1
 \\
  1 & -1 & 1 & -1
 \\
  1 & -1 & -1 & 1
 \end{array}\right)
  \left(\begin{array}{c}
 \vf_{0}(2u,z+\Om_0)
 \\
  \vf_{1}(2u,z+\Om_1)
 \\
  \vf_{2}(2u,z+\Om_2)
 \\
  \vf_{3}(2u,z+\Om_3)
 \end{array}\right)\,.
 \end{array}
 \eq
We also use the standard identity
  \beq\label{ra720}
 \begin{array}{c}
  \displaystyle{
\sum\limits_{a=0}^3\wp(z+\Om_a)=4\wp(2z)\,.
  }
 \end{array}
 \eq

\paragraph{The function $v(z,u)$.}
For an arbitrary tuple $\nu=(\nu_0,\nu_1,\nu_2,\nu_3)$,
using the functions (\ref{ra717})--(\ref{ra718}), define
  \beq\label{ra721}
  \begin{array}{c}
  \displaystyle{
v(z,u)\equiv v(z,u|\nu)=\sum\limits_{a=0}^3\nu_a\vf_a(2z,u+\Om_a)=\sum\limits_{a=0}^3
\nu_a \exp(4\pi \imath z\p_\tau\Om_a)\phi(2z,u+\Om_a)\,,
 }
 \end{array}
 \eq
and its partial derivative
  \beq\label{ra722}
  \begin{array}{c}
  \displaystyle{
v'(z,u)=\p_uv(z,u)=\sum\limits_{a=0}^3\nu_a \exp(4\pi \imath z\p_\tau\Om_a)f(2z,u+\Om_a)\,.
 }
 \end{array}
 \eq
Also,
\beq\label{ra723}
v(z,u)v(-z,u)=\sum\limits_{a=0}^3\Big(\nu_a^2\wp(u+\Om_a)-\bar\nu_a^2\wp(z+\Om_a)\Big)
=-v(z,u)v(z,-u)\,,
\eq
where the transformed parameters are
  \beq\label{ra724}
 \begin{array}{c}
  \left(\begin{array}{c}
 \bar\nu_0
 \\
 \bar\nu_1
 \\
 \bar\nu_2
 \\
 \bar\nu_3
 \end{array}\right)
 =
   \displaystyle{\frac12\,}
 \left(\begin{array}{cccc}
 1 & 1 & 1 & 1
 \\
  1 & 1 & -1 & -1
 \\
  1 & -1 & 1 & -1
 \\
  1 & -1 & -1 & 1
 \end{array}\right)
  \left(\begin{array}{c}
 \nu_0
 \\
 \nu_1
 \\
 \nu_2
 \\
 \nu_3
 \end{array}\right)\,.
 \end{array}
 \eq
We also have
\beq\label{ra725}
v(-z,-u)=-v(z,u)\,.
\eq
Differentiating (\ref{ra723}) with respect to $u$ gives
  \beq\label{ra726}
  \begin{array}{c}
  \displaystyle{
v(z,u)v'(z,-u)-v(z,-u)v'(z,u)=\sum\limits_{a=0}^3\nu_a^2\wp'(u+\Om_a)\,.
 }
 \end{array}
 \eq
In \cite{MMZ}, the following identities were also used:
\beq\label{ra727}
  \begin{array}{c}
  \displaystyle{
v(x,u)\phi(x+y,w-u)+v(x,w)\phi(x-y,u-w)+v(y,-u)\phi(x+y,u+w)=
 }
 \\ \ \\
   \displaystyle{
=v(y,w)\phi(x-y,u+w)\,,
}
\end{array}
\eq
and
\beq\label{ra728}
\begin{array}{c}
\phi(z,u-w)(v'(0,w)-v'(0,u))
= 2v(-z,w)f(z,u+w)+2v(z,u)f(-z,u+w)+
\\ \ \\
+v'(-z,w)\phi(z,u+w)+v'(z,u)\phi(-z,u+w)\,,
\end{array}
\eq
where
  \beq\label{ra729}
  \begin{array}{c}
  \displaystyle{
v'(0,u)=\sum\limits_{a=0}^3\nu_a f(0,u+\Om_a)=-\sum\limits_{a=0}^3\nu_a E_2(u+\Om_a)=
-\sum\limits_{a=0}^3\nu_a\wp(u+\Om_a)+\frac{\vth'''(0)}{3\vth'(0)}\,\sum\limits_{a=0}^3\nu_a\,.
 }
 \end{array}
 \eq
A useful degeneration of (\ref{ra727}):
\beq\label{ra730}
\begin{aligned}
 v'(y,u)
 =&v(y,u)\bigl(E_1(x+y)+E_1(y-x)\bigr)+v(x,-u)\phi(x+y,2u)-v(x,u)\phi(y-x,2u).
\end{aligned}
\eq

\paragraph{Acknowledgments.}
The work of A. Zotov was performed within the framework of
the state assignment at Steklov Mathematical Institute of Russian Academy of Sciences.

The work of D. Domanevsky was supported by the Foundation for the Advancement of Theoretical Physics and Mathematics ``BASIS".

During the preparation of this work, the authors used ChatGPT for language, grammar and editorial
refinement, typographical and presentational corrections, LaTeX assistance, and supplementary checking
for possible errors and gaps. After using this tool, the authors reviewed and edited the content as needed
and take full responsibility for the content of the published article.

\end{document}